\documentclass[reprint,aps,prx,amsmath,amssymb,superscriptaddress,longbibliography,nofootinbib]{revtex4-2}

\usepackage{graphicx}
\usepackage{bm}
\usepackage{xcolor}
\usepackage{tikz}
\usetikzlibrary{positioning,arrows.meta,fit,backgrounds}
\usepackage[colorlinks=true,linkcolor=blue!50!black,citecolor=blue!50!black,urlcolor=blue!50!black]{hyperref}

\newcommand{\kstar}{k^\star}
\newcommand{\ev}[1]{\langle #1\rangle}
\newcommand{\LN}{\mathrm{LN}}
\newcommand{\MLP}{\mathrm{MLP}}

\begin{document}

\title{Hamiltonian-blind forecasting of quantum many-body observables with an in-context transformer propagator}

\author{Alessio Pecilli}
\author{Matteo Rosati}
\affiliation{Dipartimento di Ingegneria Civile, Informatica e delle Tecnologie Aeronautiche, Universit\`a degli Studi Roma Tre, Via della Vasca Navale 79, 00146 Rome, Italy}

\date{\today}

\begin{abstract}
Machine-learning forecasters of quantum many-body dynamics are usually trained and tested on a single Hamiltonian, and in that setting it was found that a linear map from past to future observables is as accurate as a transformer. We study a setting in which this simplicity is lost: the Hamiltonian, its couplings and its interaction graph are unknown and change from one input to the next, while the forecaster sees only a short window, the context, of one- and two-qubit expectation values of the system it must predict. We introduce the Hamiltonian-blind in-context propagator (HaBICoP), a hybrid model in which a permutation-equivariant space--time transformer reads the context and builds a norm-preserving linear generator that propagates a learned latent state. On ten-qubit transverse-field Ising models on random graphs with unseen couplings, HaBICoP keeps the relative error of single-qubit expectations below $50\%$ for 12--42 time steps, against 4--5 steps for dynamic mode decomposition (DMD), a linear predictor identified from the same context. Furthermore, a single HaBICoP model trained on six Hamiltonian families outperforms DMD on all of them without being told the family, and the same architecture forecasts open systems with unknown dissipation rates. Finally, we observe that in closed systems no forecaster, linear or learned, predicts two-qubit correlators point by point for more than a few steps; we argue that the obstacle is the reconstruction of the hidden quantum state rather than the identification of the Hamiltonian, and that models learning the state from the context are the way forward.
\end{abstract}

\maketitle

\section{Introduction}
\label{sec:intro}

Predicting how a quantum many-body system evolves is the central task of quantum dynamics, and it is hard: exact simulation costs memory exponential in the number of qubits, tensor-network methods~\cite{schollwock2011,paeckel2019} are limited by the growth of entanglement after a quench, and neural-network quantum states~\cite{carleo2017,schmitt2020}, like every simulation method, require the Hamiltonian. A complementary, data-driven route treats the measured observables as a time series and learns to forecast them directly~\cite{mazza2021,kaneko2025,pugzlys2025,perciavalle2026}. This is natural for quantum simulators and processors, where local expectation values are what an experiment returns~\cite{bernien2017,kim2023}.

So far this route has been explored with a fixed Hamiltonian, and there forecasting turns out to be surprisingly simple. Perciavalle \emph{et al.}~\cite{perciavalle2026} trained forecasters on many trajectories of one chaotic PXP chain~\cite{bernien2017,turner2018}, differing only in their initial state, and found that a linear forecaster (DLinear~\cite{zeng2023}) matches or beats a transformer~\cite{vaswani2017}; furthermore, dynamic mode decomposition (DMD) applied to a long record of a single trajectory forecasts long-time many-body dynamics~\cite{kaneko2025}. The structure of closed-system dynamics makes this plausible: every expectation value is a sum of oscillations at the Bohr frequencies $E_m-E_n$ of the Hamiltonian $H$; sampled at fixed time steps, it therefore obeys a linear recurrence whose coefficients depend only on the spectrum of $H$, and are the same for every observable and every initial state.  A linear map learned for one Hamiltonian can thus transfer to new initial states.

In practice, however, the Hamiltonian is rarely fixed: different devices, samples or disorder realizations have different couplings and connectivities, calibrations drift, and a forecaster should not need to be retrained for every new analyzed system. In this work we therefore ask what happens when the Hamiltonian is not fixed, formulating a \emph{Hamiltonian-blind} forecasting task, in which the Hamiltonian, its couplings and its interaction graph change from one input to the next and are never given: the forecaster sees only a short window of past one- and two-qubit expectation values of the system, the \emph{context}, and must infer from it whatever it needs to predict the future. In machine-learning terms, this is in-context learning~\cite{brown2020,garg2022}: the model is trained once, across many systems, and adapts to a new system only by reading its context, without any retraining. The coefficients of the recurrence above now change with every input, and must be identified from a context far shorter than the recurrence itself, putting linear predictors at a disadvantage. 

In order to tackle the challenges of predicting an unseen dynamics, we introduce the Hamiltonian-blind in-context propagator (HaBICoP), a transformer whose latent dynamics mirrors the structure of closed quantum systems, and alternates spatial and temporal attention layers to learn both connectivities and dynamics. 
Numerical tests show that, while linear prediction identified from each context does not survive this change, HaBICoP trained across thousands of Hamiltonians does.
Indeed, testing on ten-qubit transverse-field Ising models with random connectivity graph never seen in training, HaBICoP keeps single-qubit predictions within $50\%$ relative error for 3 to 9 times as many steps as in-context DMD; furthermore, a single model trained on six Hamiltonian families outperforms in-context DMD on all of them without being told which family it is facing. Two-qubit correlators are harder: neither HaBICoP nor the linear baselines predict them point by point for more than a few steps. Our diagnostics suggest that the main obstacle in this direction might reside in the reconstruction of the quantum state, rather than the dynamics itself. 
Finally, we show that HaBICoP has similar performance also in the reconstruction of open quantum system dynamics. 

Our results thus establish transformers as viable forecasters of many-body quantum dynamics in Hamiltonian-blind settings, paving the way for their application under realistically changing conditions without re-training. 

The paper is structured as follows: in Sec.~\ref{sec:related} we present a mini-review of related works across distinct subfields; in Sec.~\ref{sec:task} we introduce the Hamiltonian-blind forecasting task, discuss the performance metrics and the main linear baseline; in Sec.~\ref{sec:model} we describe in full detail HaBICoP and its training method; in Sec.~\ref{sec:results} we present our results; finally, in Sec.~\ref{sec:discussion} we discuss their significance and discuss open problems.

\section{Related work}
\label{sec:related}

Predicting complex quantum dynamics is a paramount problem across classical and quantum computing and simulation; here we summarize relevant recent work on the subject, highlighting the differences with our setting. 

The closest setting to the one we studied is forecasting quantum dynamics from data, when the Hamiltonian is either fixed and unknown, or it changes from the training to the prediction phase, but it is given as input to the forecaster~\cite{mohseni2024,an2025,qi2026}.
The DMD~\cite{schmid2010,kutz2016} method, a finite-dimensional approximation of the Koopman operator~\cite{koopman1931,rowley2009}, has been applied to nonequilibrium many-body dynamics~\cite{yin2023} and to forecast the long-time dynamics of a single observable from a long record of one trajectory~\cite{kaneko2025}. Neural networks have been used to learn time-local generators of open quantum dynamics~\cite{mazza2021}, to predict many-body observables and scrambling~\cite{mohseni2024}, and to extrapolate spin dynamics in time and space~\cite{pugzlys2025}; in this context, also transformers have been shown to forecast chaotic semiclassical many-body dynamics, reproducing its statistics but not the individual trajectories~\cite{jang2026}.

The related subject of Hamiltonian learning~\cite{bairey2019,qi2019,li2020,anshu2021,huang2023,hangleiter2024,franca2024} studies a different task, where access to a fixed unknown Hamiltonian is provided via quantum states or dynamics directly, and the objective is to reconstruct it efficiently in terms of the number of samples and measurements performed. In particular, two-stage approaches first estimate the Hamiltonian parameters from local observables and then predict the dynamics from them~\cite{an2025}. Even knowing the exact Hamiltonian, however, does not turn one- and two-qubit observables into a closed dynamical system: their equations of motion involve three-qubit correlators, whose equations involve four-qubit ones, and so on (operator growth~\cite{parker2019,nahum2018}). A forecaster that sees only low-weight observables thus needs memory of the hidden state of the system.

Finally, the capability of in-context learning was first observed in language models~\cite{brown2020}. It can be performed by transformers even on simple function classes such as linear regression~\cite{garg2022,akyurek2023,vonoswald2023}, and has by now been extended to various complex tasks such as: the identification of dynamical systems~\cite{forgione2023,bao2026}, operator learning~\cite{yang2023}, and zero-shot forecasting of time series and classical dynamical systems~\cite{gruver2023,ansari2024,das2024,zhang2025,lai2026}. The objective of this paper is precisely to study in-context learning for quantum many-body dynamics.

\section{Task and data}
\label{sec:task}

\subsection{Hamiltonian-blind forecasting}

We consider $n$ qubits evolving under an unknown, time-independent Hamiltonian $H$ on an unknown interaction graph, sampled at a known time step $\Delta t$: $|\psi_{t+1}\rangle = e^{-iH\Delta t}|\psi_t\rangle$, with $\hbar=1$ and time in units of the inverse typical coupling. The underlying quantum state is never observed directly, but at every time step we observe the expectation values of all one- and two-weight Pauli strings,
\begin{equation}
  N_t[i,a] = \ev{\sigma^a_i}_t, \qquad E_t[i,j,a,b] = \ev{\sigma^a_i\sigma^b_j}_t \quad (i\neq j),
  \label{eq:obs}
\end{equation}
with $a,b\in\{x,y,z\}$, i.e.\ $M = 3n + 9n(n-1)/2$ real numbers per step ($M=435$ for $n=10$); we call $o_t=(N_t,E_t)$ the entire data-frame at step $t$.

The \emph{context} is a window of consecutive frames $o_{t_0},o_{t_0+1},\dots,o_{t_0+T}$ of one trajectory. Its length $T$ is the number of time steps it spans: the forecaster sees $T+1$ frames, covering a time $T\Delta t$. The task is to predict the following $K$ frames $o_{t_0+T+k}$, $k=1,2,\dots, K$; we evaluate up to horizon $K=64$. The context is the only information the forecaster has about the system: the Hamiltonian, its parameters and its connectivity graph are never given, and they are different for every observed trajectory. For simplicity, we assume that the expectation values are given exactly, as if each were measured with infinitely many shots, i.e., leaving aside shot-noise arising from finite statistics~\cite{huang2020}.

\subsection{Hamiltonian families and data sets}

\begin{table*}[t]
\caption{The six Hamiltonian families. Every trajectory has its own Hamiltonian: the graph and all parameters are drawn independently for each trajectory. Random graphs are Erd\H{o}s--R\'enyi graphs $G(n,p)$~\cite{erdos1959,gilbert1959} with $p=3/(n-1)$ (mean degree about 3), resampled until connected; $\mathcal E$ is the set of edges. $\mathcal U[a,b]$ is the uniform distribution and $\mathcal N(\mu,\sigma^2)$ the normal one. $X_i,Y_i,Z_i$ are the Pauli matrices of qubit $i$.}
\label{tab:families}
\begin{ruledtabular}
\footnotesize
\begin{tabular}{lllp{4.6cm}}
Family & Graph & Hamiltonian & Parameters \\
\hline
TFIM (reference) & random graph & $-\sum_{(ij)\in\mathcal E}J_{ij}Z_iZ_j-\sum_i h_iX_i$ & $J_{ij},h_i\sim\mathcal U[0.5,1.5]$\\
XXZ & random graph & $\sum_{(ij)\in\mathcal E}J_{ij}(X_iX_j+Y_iY_j+\Delta Z_iZ_j)+\sum_i h_iZ_i$ & $J_{ij}\sim\mathcal U[0.5,1.5]$, $\Delta\sim\mathcal U[0.5,1.5]$, $h_i\sim\mathcal U[0,0.5]$\\
Disordered Heisenberg & random graph & as XXZ, with $\Delta=1$ & $J_{ij}\sim\mathcal U[0.5,1.5]$, $h_i\sim\mathcal U[-1,1]$\\
Long-range Ising & all pairs & $-\sum_{i<j}J_0\,r_{ij}^{-\alpha}Z_iZ_j-\sum_i h_iX_i$ & $J_0,h_i\sim\mathcal U[0.5,1.5]$, $\alpha\sim\mathcal U[1,3]$\\
Uniform TFIM chain & open chain & $-J\sum_{i=1}^{n-1}Z_iZ_{i+1}-h\sum_i X_i$ & $J,h\sim\mathcal U[0.2,2]$\\
Disordered TFIM chain & open chain & $-\sum_{i=1}^{n-1}J_iZ_iZ_{i+1}-\sum_i X_i$ & $J_i\sim\mathcal N(1,1)$\\
\end{tabular}
\end{ruledtabular}
\end{table*}

Our reference benchmark is the transverse-field Ising model (TFIM) on a random graph. To let the Hamiltonian vary also in its form, we additionally use five more families, as described in detail in Table~\ref{tab:families}: the  XXZ and disordered Heisenberg models on random graphs; a long-range Ising model in a transverse field, with couplings $J_0/r_{ij}^{\alpha}$ between the sites of a ring of $n$ positions $x_i=i+\delta_i$, $\delta_i\sim\mathcal U[-0.2,0.2]$, at distance $r_{ij}=\min(|x_i-x_j|,n-|x_i-x_j|)$; and open TFIM chains with uniform or disordered couplings, of either sign. We remark that the XXZ and Heisenberg families conserve the total magnetization $\sum_i Z_i$, while the two open chains are integrable; instead, the TFIM on random graphs and the long-range Ising model are, in general, nonintegrable. The Hamiltonians' parameters are sampled from the given intervals for each new data trajectory.

The data are generated starting from random product states, each qubit in an independent pure state drawn uniformly on the Bloch sphere. We use $n=10$ and $\Delta t=0.1$, and evolve the state exactly. For the reference TFIM the training set has $8000$ trajectories of $161$ frames, each with its own Hamiltonian, and the validation and test sets have $500$ each. Instead, the mixed-Hamiltonian training set has $2000$ Hamiltonians per family ($12000$ in total) and the mixed test set $600$ new Hamiltonians; we also test each family separately on $300$ new Hamiltonians. During training, we use context $T\le 96$ and horizon such that $T+K\le 160$; instead, we test with $T\le 64$ and $T+K\le 128$.

\subsection{Relative error and valid prediction time}

Here we study a variety of models with different long-time behavior. For example, after a quench from a random product state, which has on average the energy of an infinite-temperature state, the local observables of a nonintegrable system relax toward their thermal values, which at such high temperature are close to zero~\cite{dalessio2016}; this is observed in the TFIM on random graphs, e.g., Fig.~\ref{fig:example}. Instead, conservation laws change the late-time values: in the XXZ and Heisenberg families $\ev{Z_i}$ relaxes approximately toward the conserved mean magnetization $\sum_j\ev{Z_j}/n$ rather than to zero, while in the integrable chains local observables are constrained by many conserved quantities~\cite{dalessio2016} and, for $n=10$, show finite-size revivals, so they need not become small. 

It can therefore happen that the observables become small; there, the absolute prediction error is misleading, since forecasting zero would look accurate. We therefore measure the error relative to the size of the true signal at each prediction step $k$,
\begin{align}
  \epsilon_1(k) &= \frac{\ev{\mathrm{RMSE}_1(k)}}{\ev{A_1(k)}}, \label{eq:rel}\\
  \mathrm{RMSE}_1(k) &= \Big(\tfrac{1}{3n}\textstyle\sum_{i,a}\big(\hat N_{t_k}[i,a]-N_{t_k}[i,a]\big)^2\Big)^{1/2},\\
  A_1(k) &= \Big(\tfrac{1}{3n}\textstyle\sum_{i,a} N_{t_k}[i,a]^2\Big)^{1/2},
\end{align}
where $t_k$ is the time of the $k$-th predicted frame, $\mathrm{RMSE}_1$ and $A_1$ are computed on each test trajectory, and $\ev{\cdot}$ averages over test trajectories; $\epsilon_2(k)$ is defined in the same way on the $9n(n-1)$ correlator entries ($i\neq j$). Note that we calculate the relative errors $\epsilon_{1,2}$ with respect to the quadratic means $A_{1,2}$ of the true values, rather than their standard means, since the observables do not have a definite sign and large values could cancel in the standard mean. Furthermore, $A_{1,2}$ are also exactly the errors of the trivial forecast $\hat o=0$, so $\epsilon=1$ means ``no better than predicting zero''. Finally, the relative error also remains meaningful when the observables stay large: there it is the absolute error divided by a quantity of order one, and since at each step all forecasters are divided by the same amplitude, it never changes their ranking at a given step.

We define the \emph{valid prediction time} $\kstar_1$ ($\kstar_2$) as the largest $k$ such that $\epsilon_1(k')\le 0.5$ [$\epsilon_2(k')\le 0.5$] for all $k'\le k$. This is the number of steps for which the forecast error stays below half the size of the signal, i.e.\ the forecast is at least twice as accurate as predicting zero. The name and the $50\%$ threshold choice follow the forecasting literature on chaotic systems~\cite{vlachas2020}. Because $\kstar$ is read off a mean error curve, it can change by many steps when that curve grows slowly near the threshold, as the model's does (Sec.~\ref{sec:results}); we therefore also show the full error curves alongside $\kstar$ and report how $\kstar$ changes with the threshold.

For the evaluation on the test set, we use two different protocols. In the \emph{quench protocol} (A) the context starts at $t_0=0$, from the product initial state, and the prediction starts at step $T$: ``watch the quench, then predict''. In the \emph{fixed-start protocol} (B) the prediction always starts at step $t=64$ and the context is the window of the $T$ preceding steps; this separates the length of the context from the position along the trajectory, and enables the context to start from a potentially entangled state (for $T=64$ the two protocols coincide). Instead, training windows start at random times along the trajectories, so the model sees contexts of both kinds during training.

\subsection{Linear baseline}
\label{sec:baselines}

We compare with dynamic mode decomposition (DMD)~\cite{schmid2010,kutz2016} fitted on the context, i.e.\ exact DMD with ridge regularization. The context frames are stacked as columns of $X=[o_{t_0},\dots,o_{t_0+T-1}]$ and $Y=[o_{t_0+1},\dots,o_{t_0+T}]$, both $M\times T$, and the one-step map is the ridge solution
\begin{align}
  W&=\arg\min_{W'}\big(\|Y-W'X\|_F^2+\lambda\|W'\|_F^2\big)\nonumber\\
   &=Y(X^{\top}X+\lambda\mathbf 1)^{-1}X^{\top},
  \label{eq:dmd}
\end{align}
computed in its $T\times T$ dual form ($\lambda=10^{-3}$, no centering, no rank truncation, no clipping). The forecast is $\hat o_{T+k}=W^k o_{t_0+T}$. We also use DMD with a delay embedding, in which the state is the stack of the last four frames, as in Hankel DMD~\cite{kaneko2025}; its valid prediction times coincide with those of the single-frame version within one step, so we report the latter. In-context DMD uses exactly the information available to the model, requires no training and adapts to every system, but it must estimate a map on $M=435$ observables from $T$ pairs of frames.

DMD differs from DLinear~\cite{zeng2023}, the linear forecaster of Ref.~\cite{perciavalle2026}, in three ways: DLinear is fitted offline on many trajectories of one Hamiltonian, rather than on the context; it maps the past of each observable to its own future, rather than mixing all observables at one time step; and it outputs all future steps at once, rather than iterating a one-step map. The first difference is why we do not use it as our main baseline: by the recurrence argument of Sec.~\ref{sec:intro}, its coefficients depend on the spectrum, so a map fitted offline cannot follow a Hamiltonian that changes with every input. We return to DLinear in Sec.~\ref{sec:seen}, where the Hamiltonian is fixed, and report other linear forecasters in Appendix~\ref{app:linear}; none changes the picture. As a reference for how fast the observables move, we also show persistence, $\hat o_{T+k}=o_T$.

\section{Model and training}
\label{sec:model}

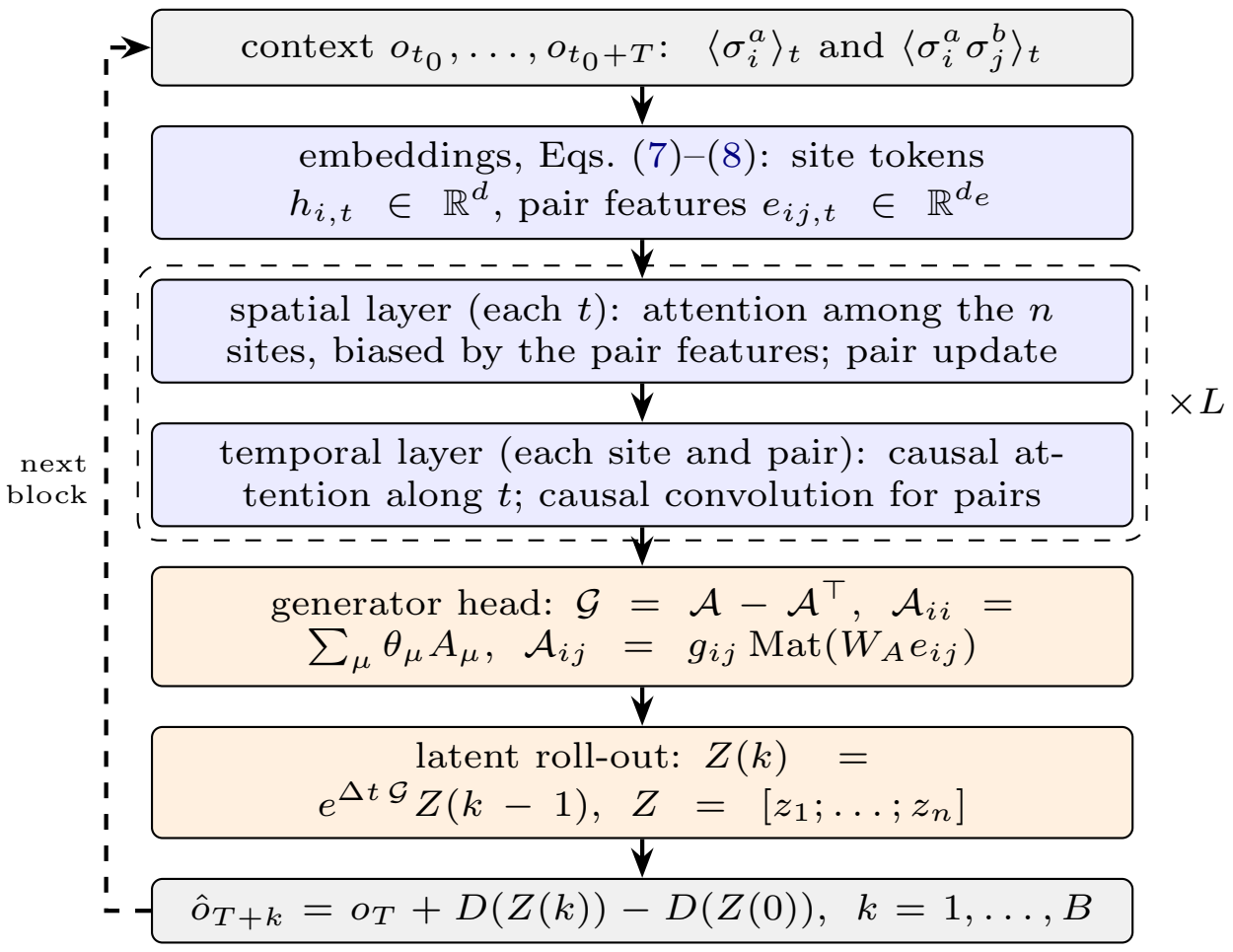
\begin{figure}[t]
\centering
\begin{tikzpicture}[
  font=\scriptsize, node distance=2.6mm,
  box/.style={draw, rounded corners=2pt, align=center, inner sep=2.5pt, text width=6.4cm},
  data/.style={box, fill=gray!12},
  body/.style={box, fill=blue!8},
  head/.style={box, fill=orange!12},
  arr/.style={-{Stealth[length=2mm]}, thick}]
\node[data] (in) {context $o_{t_0},\dots,o_{t_0+T}$: \ $\ev{\sigma_i^a}_t$ and $\ev{\sigma_i^a\sigma_j^b}_t$};
\node[body, below=of in] (emb) {embeddings, Eqs.~(\ref{eq:emb_h})--(\ref{eq:emb_e}): site tokens $h_{i,t}\in\mathbb R^{d}$, pair features $e_{ij,t}\in\mathbb R^{d_e}$};
\node[body, below=of emb] (sp) {spatial layer (each $t$): attention among the $n$ sites, biased by the pair features; pair update};
\node[body, below=of sp] (tm) {temporal layer (each site and pair): causal attention along $t$; causal convolution for pairs};
\node[head, below=of tm] (gen) {generator head: $\mathcal G = \mathcal A - \mathcal A^{\top}$, \ $\mathcal A_{ii}=\sum_\mu\theta_\mu A_\mu$, \ $\mathcal A_{ij}=g_{ij}\,\mathrm{Mat}(W_A e_{ij})$};
\node[head, below=of gen] (prop) {latent roll-out: $Z(k) = e^{\Delta t\,\mathcal G} Z(k-1)$, \ $Z=[z_1;\dots;z_n]$};
\node[data, below=of prop] (out) {$\hat o_{T+k} = o_T + D(Z(k)) - D(Z(0))$, \ $k=1,\dots,B$};
\begin{scope}[on background layer]
\node[draw, dashed, rounded corners, fit=(sp)(tm), inner sep=2.5pt, label={[font=\scriptsize]east:$\times L$}] {};
\end{scope}
\draw[arr] (in) -- (emb); \draw[arr] (emb) -- (sp); \draw[arr] (sp) -- (tm); \draw[arr] (tm) -- (gen);
\draw[arr] (gen) -- (prop); \draw[arr] (prop) -- (out);
\draw[arr, dashed] (out.west) -- ++(-3mm,0) |- node[pos=0.25, left, align=right, font=\tiny]{next\\block} (in.west);
\end{tikzpicture}
\caption{The Hamiltonian-blind in-context propagator (HaBICoP). Gray: data; blue: transformer body (Secs.~\ref{sec:emb}--\ref{sec:temporal}); orange: generator head (Sec.~\ref{sec:head}). No layer depends on $n$ or on a site index, so the model is equivariant under relabeling of the qubits and runs unchanged on any $n$. Predictions are made in blocks of $B=16$ steps; to predict further, a block is appended to the context and the model is run again (dashed arrow).}
\label{fig:model}
\end{figure}

HaBICoP (Fig.~\ref{fig:model}) reads the context with a transformer body that alternates operations among the qubits and operations along time, and passes the resulting representation to a head that builds a linear generator for a latent state and propagates it. We first recall what an attention layer does, then describe each part with the equations that define it; all hyperparameters are those of Table~\ref{tab:hyper}.

\subsection{Attention in brief}

Transformers~\cite{vaswani2017} process a set of vectors, or \emph{tokens}, $x_1,\dots,x_N\in\mathbb R^d$. An \emph{attention} layer replaces each token by a weighted average of all of them, with weights computed from the tokens themselves:
\begin{equation}
  u_r=\sum_{s}\alpha_{rs}\,v_s,\qquad \alpha_{rs}=\frac{\exp(q_r\cdot k_s/\sqrt{d_h}+b_{rs})}{\sum_{s'}\exp(q_r\cdot k_{s'}/\sqrt{d_h}+b_{rs'})},
  \label{eq:attn}
\end{equation}
where the \emph{query} $q_r=W_Qx_r$, the \emph{key} $k_s=W_Kx_s$ and the \emph{value} $v_s=W_Vx_s$ are learned linear projections, and $b_{rs}$ is an optional additive bias. The weights $\alpha_{rs}$ are nonnegative and sum to one over $s$: each token decides, from its content, which other tokens to read. \emph{Multi-head} attention runs $n_h$ such operations in parallel on projections of dimension $d_h=d/n_h$ and concatenates their outputs, which a matrix $W_O$ maps back to $\mathbb R^d$. In \emph{causal} attention a token at time $t$ may only read tokens at times $s\le t$. 

Every layer below is applied as $x\leftarrow x+f(\LN(x))$: the input is normalized by layer normalization $\LN$~\cite{ba2016}, which rescales each vector to zero mean and unit variance and then applies a learned elementwise affine map, and the output of the operation $f$ is added to the input (a residual connection). $\MLP$ denotes a two-layer perceptron, $\MLP(x)=W_2\,\mathrm{GELU}(W_1x+b_1)+b_2$, with a hidden layer four times wider than its output and the Gaussian error linear unit $\mathrm{GELU}$~\cite{hendrycks2016} as nonlinearity; the feed-forward block of a transformer layer is $x\leftarrow x+\MLP(\LN(x))$.

\subsection{Embeddings}
\label{sec:emb}

Each qubit $i$ at each context position $t=0,\dots,T$ becomes a \emph{site token}, and each ordered pair $(i,j)$ a \emph{pair feature}:
\begin{align}
  h_{i,t}&=\MLP_n\big(N_t[i,:],\,\log\Delta t\big)+\mathrm{PE}(t)\in\mathbb R^{d}, \label{eq:emb_h}\\
  e_{ij,t}&=\MLP_e\big(E_t[i,j,:]\big)\in\mathbb R^{d_e}\quad(i\ne j),\qquad e_{ii,t}=0. \label{eq:emb_e}
\end{align}
The site token reads the three single-qubit expectations of qubit $i$ and the time step; the pair feature reads the nine correlators of the pair. $\mathrm{PE}(t)$ is the sinusoidal positional encoding~\cite{vaswani2017}, $\mathrm{PE}(t)_{2l}=\sin(\omega_lt)$, $\mathrm{PE}(t)_{2l+1}=\cos(\omega_lt)$ with $\omega_l=10^{-8l/d}$, of the position inside the context window (not of the absolute time). 

We observe that our embedding discards the qubit index information: qubits are distinguished only through their observables, so relabeling the qubits relabels the tokens and nothing else.

\subsection{Spatial layer}
\label{sec:spatial}

At each context position $t$, separately and in parallel, the spatial layer lets the $n$ site tokens exchange information, using the pair features to decide which qubits read which. With $x_i=\LN(h_{i,t})$ and $\tilde e_{ij}=\LN(e_{ij,t})$ (and $\tilde e_{ii}=0$), head $\eta$ of a multi-head attention computes
\begin{align}
  s^{\eta}_{ij}&=q^{\eta}_i\cdot k^{\eta}_j/\sqrt{d_h}+w_\eta^{\top}\tilde e_{ij}, \qquad \alpha^\eta_{ij}=\mathrm{softmax}_j\big(s^\eta_{ij}\big),\label{eq:sp_logits}\\
  u^\eta_i&=\sum_{j}\alpha^\eta_{ij}\big(v^\eta_j+W^\eta_{ev}\,\tilde e_{ij}\big),\label{eq:sp_values}
\end{align}
and the site tokens are updated as $h_{i,t}\leftarrow h_{i,t}+W_O[u^1_i;\dots;u^{n_h}_i]$, followed by a feed-forward block. The \emph{pair bias} $w_\eta^{\top}\tilde e_{ij}$ in Eq.~(\ref{eq:sp_logits}) lets the measured correlations steer the attention, so that the network can learn which qubits interact; the term $W^\eta_{ev}\tilde e_{ij}$ in Eq.~(\ref{eq:sp_values}) carries the content of the pair features into the site tokens. Then each pair feature is updated from the two qubits it connects,
\begin{equation}
  e_{ij,t}\leftarrow e_{ij,t}+\MLP_{eu}\big([\LN(e_{ij,t});\,(W_a x'_i)\odot(W_b x'_j)]\big),
  \label{eq:pair_update}
\end{equation}
where $x'_i=\LN(h_{i,t})$ is computed from the updated site tokens (the layer normalizations in Eq.~(\ref{eq:pair_update}) have their own parameters), $\odot$ is the elementwise product and $[\,\cdot\,;\cdot\,]$ concatenation, and symmetrized, $e_{ij,t}\leftarrow(e_{ij,t}+e_{ji,t})/2$, with $e_{ii,t}=0$. The pair features are therefore symmetric under the exchange of the two qubits. All operations treat the qubits identically, so the layer is equivariant under their permutations.

\subsection{Temporal layer}
\label{sec:temporal}

The temporal layer acts on each qubit separately and lets its token read its own past. For the site tokens it is a causal multi-head attention along $t$, Eq.~(\ref{eq:attn}) with $s\le t$, in which queries and keys are rotated by rotary position embeddings (RoPE)~\cite{su2024}: pairs of components of $q_t$ and $k_s$ are rotated by angles proportional to $t$ and $s$, so that $q_t\cdot k_s$ depends only on the time difference $t-s$, as befits dynamics that are invariant under time translations. A feed-forward block follows. For the pair features, attention along time for all $n(n-1)$ pairs would be expensive, and we use instead a causal depthwise convolution of width four,
\begin{equation}
  e_{ij,t}\leftarrow e_{ij,t}+\sum_{\tau=0}^{3}c_\tau\odot\LN(e_{ij,t-\tau})+c_b,
  \label{eq:conv}
\end{equation}
with learned vectors $c_\tau,c_b\in\mathbb R^{d_e}$ (terms with $t-\tau<0$ are zero), which lets each pair feature see its recent history. Causality makes the output at position $t$ depend only on the frames up to $t$, so one pass of the network yields the representation of every prefix of the context; we use this in training (Sec.~\ref{sec:training}).

The choice to alternate spatial and temporal layers is both computationally advantageous and physically meaningful. Indeed, full attention among all $n(T+1)$ site tokens would cost $O(n^2T^2)$ per layer; factorizing it into a spatial and a temporal layer, as in divided space--time attention for video~\cite{bertasius2021}, costs $O(n^2T+nT^2)$. This further keeps the two symmetries of the problem apart: permutations of the qubits act only on the spatial layer, translations in time only on the temporal one. Stacking $L$ blocks, each a spatial layer followed by a temporal one, lets information flow in both directions: already after one block, a qubit can use the past of the other qubits. A final layer normalization is applied to $h$ and $e$.

\subsection{Structured generator head}
\label{sec:head}

The head is applied at the last context position $T$. It maps the site tokens to per-qubit latent vectors and a global coefficient vector,
\begin{equation}
  z_i=W_z h_{i,T}\in\mathbb R^{m},\qquad \theta=W_\theta\,\frac1n\sum_i h_{i,T}\in\mathbb R^{n_b},
  \label{eq:latent}
\end{equation}
and builds an $nm\times nm$ matrix $\mathcal A$ from $m\times m$ blocks,
\begin{equation}
  \mathcal A_{ii}=\sum_{\mu=1}^{n_b}\theta_\mu A_\mu,\qquad \mathcal A_{ij}=g_{ij}\,\mathrm{Mat}(W_Ae_{ij,T})\ \ (i\ne j),
  \label{eq:blocks}
\end{equation}
with gate $g_{ij}=\sigma(w_g^{\top}e_{ij,T}+b_g)$,
where $A_1,\dots,A_{n_b}$ are learned matrices shared by all qubits, $\mathrm{Mat}$ reshapes a vector of length $m^2$ into an $m\times m$ matrix, and $\sigma$ is the logistic function, so that the gate $g_{ij}\in(0,1)$ can switch the coupling between qubits $i$ and $j$ off. The latent state $Z=[z_1;\dots;z_n]\in\mathbb R^{nm}$ is propagated with the generator $\mathcal G=\mathcal A-\mathcal A^{\top}$,
\begin{equation}
  Z(0)=Z,\qquad Z(k)=e^{\Delta t\,\mathcal G}\,Z(k-1),
  \label{eq:rollout}
\end{equation}
and decoded into single-qubit and pair observables by a linear and a bilinear map,
\begin{align}
  D_N[Z]_{i,a}&=\tanh\big(D_n z_i+c\big)_a,\label{eq:dec_n}\\
  D_E[Z]_{ij,ab}&=\tanh\Big(\mathrm{Sym}\big[z_i^{\top}B_{ab}\,z_j+\beta_{ab}\big]\Big),\label{eq:dec_e}
\end{align}
where $B_{ab}\in\mathbb R^{m\times m}$ and $\beta_{ab}$ are learned for each of the nine pairs $(a,b)$, and $\mathrm{Sym}$ averages the entries $(i,j,ab)$ and $(j,i,ba)$, so that the decoded correlators obey $E[i,j,a,b]=E[j,i,b,a]$. Finally the prediction is anchored to the last observed frame,
\begin{equation}
  \hat o_{T+k}=o_T+D[Z(k)]-D[Z(0)],\qquad D=(D_N,D_E),
  \label{eq:anchor}
\end{equation}
so that it starts exactly from the last frame of the context (observed in the first block, predicted in the following ones; block roll-out, Sec.~\ref{sec:training}) and the decoder only has to describe changes.

This latent structure presents several design choices. Firstly, $\mathcal G$ is skew-symmetric, so $e^{k\Delta t\,\mathcal G}$ is orthogonal~\cite{lezcano2019}: the latent state is rotated, never amplified, and predictions over many steps cannot blow up, mirroring closed quantum dynamics. The head learns such a linear, norm-preserving dynamics in a compressed latent space instead of the $4^n$-dimensional operator space. 

Secondly, the block structure separates what each qubit does from how qubits influence each other: the diagonal blocks are combinations of $n_b$ learned single-qubit generators, selected by a global summary $\theta$ of the context, while the off-diagonal blocks are built from the pair features and gated, so that an interaction graph can be inferred. 

Thirdly, the generator is computed once per context, which is where the in-context identification of the dynamics happens; the roll-out itself is a repeated matrix--vector product. 

Finally, we note that the head can also include a contracting term, $\mathcal G=\mathcal A-\mathcal A^{\top}-SS^{\top}$ with $S$ block diagonal, for dissipative dynamics; it is switched off for the closed systems studied.

\subsection{Training}
\label{sec:training}
Here we describe the salient features employed during training of the model. 

\emph{Block roll-out.} Each application of the head predicts $B=16$ steps. Longer predictions are made in blocks: the $B$ predicted frames are appended to the context and the whole model is run again from the new last position, four times for the 64 steps used in evaluation. Each block therefore starts from a generator re-identified on the extended context.

\emph{Training windows.} Each training example is a window of one training trajectory: a context length $T\sim\mathcal U\{16,\dots,96\}$ and a start $t_0$ are drawn so that the context and the 64 following frames fit in the 161 frames of the trajectory (contexts end at most at step 96). 

\emph{Several anchors per context.} Thanks to causality (Sec.~\ref{sec:temporal}), the representation at any position $s<T$ is that of the shorter context ending at $s$. In the first block, besides the last position $T$, we apply the head at three more random positions (\emph{anchors}) $s\in[8,T)$ of the same window, each predicting the next $B$ true frames, which multiplies the supervised examples at no extra cost. The following blocks use the last position only.

\emph{Scheduled sampling.} At test time the model is fed its own predictions from the second block on, but a model trained only on true frames never learns to correct its own errors, which then compound (exposure bias). We therefore roll out $R=4$ blocks during training and, for each example, append the model's own block with probability $p$ and the true frames otherwise; $p$ grows linearly from 0 to 1 over the first half of training and then stays at 1 (scheduled sampling~\cite{bengio2015}). The appended frames are treated as constants, so gradients do not flow from one block to the previous one.

\emph{Loss.} The loss is averaged over the $R$ blocks, the examples and the anchors,
\begin{equation}
  \mathcal L=\frac1R\sum_{r=1}^{R}\Big\langle \ell^{(r)}_{\mathrm{pred}}+\lambda_{\mathrm{phys}}\,\ell^{(r)}_{\mathrm{phys}}+\lambda_\theta\|\theta\|^2\Big\rangle,
  \label{eq:loss}
\end{equation}
where the prediction term is the mean squared error on both kinds of observables,
\begin{multline}
  \ell_{\mathrm{pred}}=\frac1B\sum_{k=1}^{B}\Big[\frac{1}{3n}\sum_{i,a}\big(\hat N_{T+k}[i,a]-N_{T+k}[i,a]\big)^2\\
  +\frac{w_E}{9n(n-1)}\sum_{i\neq j}\sum_{a,b}\big(\hat E_{T+k}[i,j,a,b]-E_{T+k}[i,j,a,b]\big)^2\Big],
  \label{eq:lpred}
\end{multline}
with $w_E=1$ unless stated otherwise. The physicality term penalizes predicted two-qubit states that are not positive semidefinite: from the predicted observables of each pair we build the reduced density matrix $\hat\rho_{ij}=\frac14\sum_{a,b\in\{0,x,y,z\}}c_{ab}\,\sigma^a\otimes\sigma^b$, with $\sigma^0=\mathbf 1$, $c_{00}=1$, $c_{a0}=\hat N[i,a]$, $c_{0b}=\hat N[j,b]$ and $c_{ab}=\hat E[i,j,a,b]$, and average $\max[0,-\lambda_{\min}(\hat\rho_{ij})]$ over pairs and steps. The last term keeps the coefficients $\theta$ small.

\emph{Optimization.} We use AdamW~\cite{loshchilov2019} with gradient clipping and a learning rate with linear warm-up and cosine decay, bfloat16 mixed precision in the body and single precision in the head (the matrix exponential is computed in single precision); see Table~\ref{tab:hyper}. The reference TFIM network (Table~\ref{tab:main}) and the six-family network (Sec.~\ref{sec:families}) were trained three times, with different random seeds, which change the initialization and the order of the training windows; figures show the first seed and tables the range over the three. Over the 36 combinations of test set and context length on which we evaluated them, their valid prediction times differ by more than one step in only five, all of them cases in which the error curve stays close to the threshold over many steps, so that small differences move the crossing; their one-step errors differ by less than 0.01. The other networks were trained once. Training a model took about 5~h on one NVIDIA A100 GPU (64~GB) of the Leonardo supercomputer at CINECA.

\begin{table}[t]
\caption{Hyperparameters of the networks in this paper. All use these values, except $w_E=4$ for the six-family and single-family models (Sec.~\ref{sec:families}).}
\label{tab:hyper}
\begin{ruledtabular}
\footnotesize
\begin{tabular}{p{3.0cm}p{5.0cm}}
site and pair dimensions & $d=128$, $d_e=32$ \\
attention heads, blocks & $n_h=4$, $L=3$ \\
latent dimension, number of basis generators & $m=32$, $n_b=32$ \\
parameters & $1.45\times10^6$, of which $3.3\times10^4$ in the contracting term, used only in Sec.~\ref{sec:open} \\
initialization & $W_A=0$ (uncoupled qubits at start), $A_\mu$ with entries $\mathcal N(0,0.02^2)$ \\
RoPE & base $10^4$ \\
block length, blocks in training & $B=16$, $R=4$ \\
context length in training & $T\sim\mathcal U\{16,\dots,96\}$, 4 anchors \\
loss weights & $w_E=1$, $\lambda_{\mathrm{phys}}=0.1$, $\lambda_\theta=10^{-4}$ \\
optimizer & AdamW, $\beta=(0.9,0.95)$, weight decay $0.01$ (none on biases and normalization parameters) \\
learning rate & $3\times10^{-4}$, 2000 warm-up steps, cosine to $3\times10^{-5}$ \\
gradient clipping, batch & norm 1, 32 trajectories \\
training steps & 40\,000 \\
\end{tabular}
\end{ruledtabular}
\end{table}

\section{Results}
\label{sec:results}

\subsection{Unseen Hamiltonians of one family}

\begin{figure*}[t]
\centering
\includegraphics[width=\textwidth]{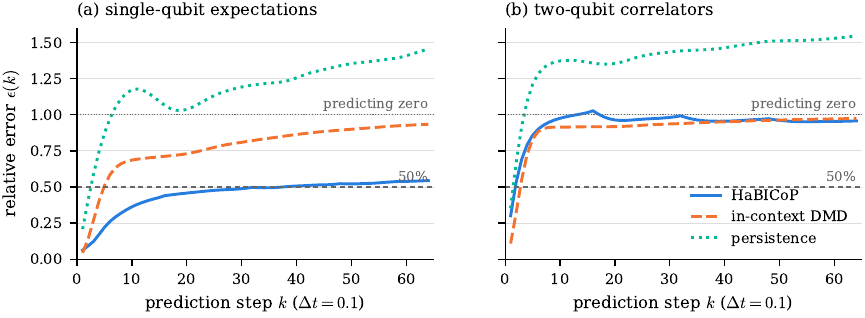}
\caption{Relative error versus prediction step on 500 TFIM test trajectories with unseen graphs, couplings and initial states (quench protocol A, context length $T=32$, $\Delta t=0.1$). (a) Single-qubit expectations, $\epsilon_1(k)$; (b) two-qubit correlators, $\epsilon_2(k)$. The dashed line is the $50\%$ threshold that defines the valid prediction time $\kstar$; the dotted line at 1 is the error of the trivial forecast $\hat o=0$. In-context DMD has the smallest one-step error but crosses the threshold after four steps; HaBICoP stays below it for 37 steps on single-qubit expectations (31--37 over three training seeds; the curve is close to the threshold between steps 26 and 44). On correlators all forecasters cross the threshold within two or three steps. First of three training seeds.}
\label{fig:rel}
\end{figure*}

\begin{table}[b]
\caption{Valid prediction time $\kstar$ (number of steps with relative error $\le 50\%$) on the TFIM test set (500 unseen Hamiltonians, quench protocol A), for single-qubit expectations ($\kstar_1$) and correlators ($\kstar_2$). For HaBICoP, the range over three training seeds; $\kstar$ is computed from the error averaged over test trajectories. Other linear forecasters are in Table~\ref{tab:linear}.}
\label{tab:main}
\begin{ruledtabular}
\begin{tabular}{lcccc}
 & $T=8$ & 16 & 32 & 64 \\
\hline
\multicolumn{5}{l}{$\kstar_1$ (single-qubit)}\\
HaBICoP        & 12--13 & 18--19 & 31--37 & 41--42 \\
In-context DMD & 4 & 4 & 4 & 5 \\
Persistence    & 2 & 2 & 2 & 2 \\
\multicolumn{5}{l}{$\kstar_2$ (correlators)}\\
HaBICoP        & 2 & 2 & 1 & 1 \\
In-context DMD & 3 & 3 & 2 & 2 \\
Persistence    & 1 & 1 & 1 & 1 \\
\end{tabular}
\end{ruledtabular}
\end{table}

Figure~\ref{fig:rel} and Table~\ref{tab:main} compare the forecasters on the TFIM test set, where every trajectory comes from a Hamiltonian and a graph never seen in training, drawn from the same distribution as the training ones. In-context DMD fits the context very well: its one-step error is small, $\epsilon_1(1)=0.034$--0.046 against 0.060--0.066 for HaBICoP. But its forecast degrades quickly, and the relative error crosses $50\%$ after 4--5 steps for every context length. The model's error grows much more slowly: it is below that of DMD at every prediction step after the first, and single-qubit expectations stay below the threshold for 12--13 steps with an 8-step context and for 31--42 steps with 32--64 steps of context (range over three training seeds), 3 to 9 times longer than DMD. Persistence, which assumes that nothing changes, crosses the threshold after two steps: the observables move appreciably within a few steps. Other linear forecasters (a recurrence with coefficients shared by all observables, and a DLinear fitted across all training Hamiltonians) give valid prediction times within one step of DMD (Appendix~\ref{app:linear}).

\emph{Dependence on the threshold.} The ratios in Table~\ref{tab:main} depend on the threshold, because for $T\ge16$ the model's error grows slowly and stays close to $50\%$ (at $T=32$, $\epsilon_1=0.44$, 0.50 and 0.54 at $k=16$, 32 and 64). With a $40\%$ threshold the model's valid prediction time is 9--12 steps against 3--4 for DMD; with $60\%$ it reaches the full 64-step window for $T=16$--64 (17 steps at $T=8$), against 4--22 steps for DMD. The model keeps the advantage at all three thresholds.

We attribute the failure of DMD mainly to the shortness of the context compared with the number of observables, although we have not exhausted its variants. With $T$ context pairs in an $M=435$-dimensional space, the regression has rank at most $T$: it captures the instantaneous motion of the observables, hence the small one-step error, but it cannot identify a generator that remains valid outside the span of the context, and the components of $o_T$ outside that span are mapped to zero, so the forecast relaxes too fast (Fig.~\ref{fig:example}). A learned forecaster brings what the linear map lacks: a prior over Hamiltonians and states, learned across thousands of different systems, which the context only needs to select.

\subsection{Context length and start time}
\label{sec:context}

\begin{figure*}[t]
\centering
\includegraphics[width=\textwidth]{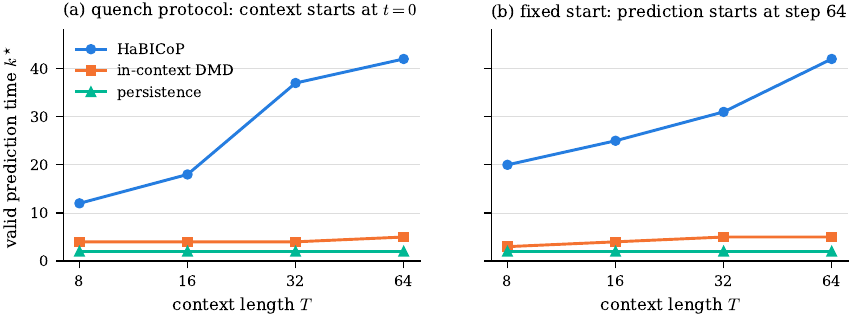}
\caption{Valid prediction time $\kstar_1$ of single-qubit expectations versus context length on the TFIM test set. (a) Quench protocol A: the context starts at $t=0$ and the prediction at step $T$. (b) Fixed-start protocol B: the prediction always starts at step 64 and the context is the preceding window of $T$ steps; at $T=64$ the two protocols coincide. With a fixed start, the valid prediction time of HaBICoP grows monotonically with the context; DMD stays at 3--5 steps in both protocols. First of three training seeds; in protocol B the other two give the same values within two steps.}
\label{fig:kT}
\end{figure*}

In the quench protocol a longer context has two effects: it gives more information on the dynamics, and it moves the start of the prediction to later times. The fixed-start protocol isolates the first effect (Fig.~\ref{fig:kT}b). With the prediction always starting at step 64, the model's valid prediction time grows monotonically with the context, from 20 steps ($T=8$) to 25, 31 and 42 steps ($T=16$, 32, 64): the model uses a longer context to identify the dynamics better. DMD gains at most two steps (3 to 5).

Comparing the two protocols at equal $T$ isolates the second effect, the start time, which acts in two opposite ways. Right after the quench the observables change fastest, and with short contexts the model predicts longer when it starts later: 20 against 12 steps for $T=8$, 25 against 18 for $T=16$. At late times, instead, the observables have relaxed to small values (the root mean square $A_1$ of the single-qubit expectations at the first predicted step is 0.30 at step 8, 0.13 at step 32 and 0.09 at step 64), and the relative error, normalized by a smaller signal, becomes more demanding: with $T=32$ the prediction starting at step 32 (protocol A) holds for 37 steps, the one starting at step 64 (protocol B) for 31. In protocol A, where both effects act together, the gain from the longer context prevails for this network, and the valid prediction time grows with $T$ over the whole range we consider; the later start probably explains why other networks (Fig.~\ref{fig:fam}, Table~\ref{tab:seen}) predict for fewer steps at $T=64$ than at $T=32$. Contexts longer than those seen in training (Sec.~\ref{sec:task}) would require a model trained on longer trajectories.

\subsection{Hamiltonian families that change from input to input}
\label{sec:families}

\begin{figure*}[t]
\centering
\includegraphics[width=\textwidth]{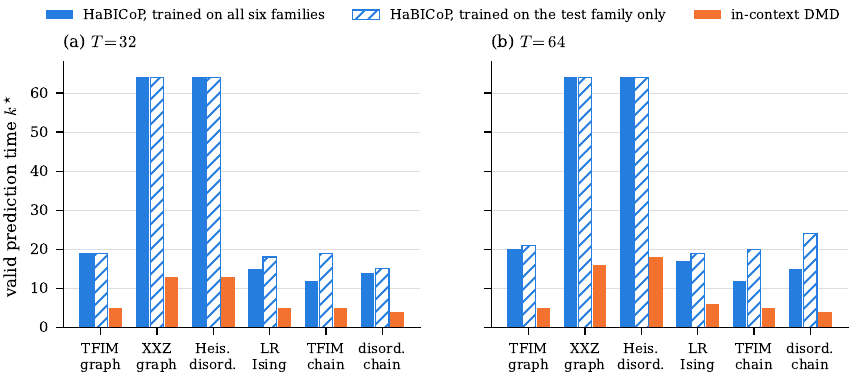}
\caption{Valid prediction time $\kstar_1$ for each of the six Hamiltonian families (300 unseen Hamiltonians per family, fixed-start protocol B: the prediction starts at step 64), for a HaBICoP model trained on all six families (solid), one trained only on the test family (hatched) and in-context DMD. (a) $T=32$; (b) $T=64$. The XXZ and Heisenberg families conserve the total magnetization $\sum_i Z_i$, and their observables vary more slowly; there both models reach the full window and DMD improves with the context length. One training run per model.}
\label{fig:fam}
\end{figure*}

We now let the form of the Hamiltonian vary as well. A single HaBICoP model trained on the six-family mixture and tested on 600 new Hamiltonians from all families reaches $\kstar_1=9$--10, 13, 15 and 15--18 for $T=8$ to 64 (quench protocol A, range over three training seeds), against 4--5 for DMD and 6--7 for the same architecture trained on the TFIM alone. Figure~\ref{fig:fam} breaks this down by family, with the prediction starting at step 64 for every context length. The six-family model beats DMD on every family and every context length, by a factor between 2.4 and 4.9 at $T=32$, e.g.\ 19 against 5 steps on the TFIM on random graphs. For the XXZ and Heisenberg families both models reach the full 64-step window for every context length; their total magnetization is conserved and their observables vary more slowly (persistence holds for 4--6 steps, against 1--3 in the other families), and DMD improves with the context length, from 5--6 steps at $T=8$ to 16--18 at $T=64$.

The six-family model does well for a forecaster that is told neither the Hamiltonian nor its family. A model trained only on the test family, on its 2000 training Hamiltonians, is equal or better on that family (the six-family model sees 2000 Hamiltonians per family, 12\,000 in total, in the same number of training steps). The gap is moderate: at $T=32$ the generalist matches the specialists on the TFIM on random graphs (19 steps) and on the XXZ and Heisenberg families, and reaches 63--93\% of their valid prediction time on the other three, e.g.\ 12 against 19 steps on the uniform TFIM chain. The quench protocol gives the same picture, with one exception: with the shortest contexts right after the quench the specialists lead clearly on the XXZ and Heisenberg families (15 against 6 and 14 against 4 steps at $T=8$), whereas with the prediction starting at step 64 both models reach the full window already at $T=8$; the first steps after the quench, when the observables change fastest, are the hard case for the generalist. In protocol A the per-family valid prediction times of the six-family model at $T=32$ and 64 are the same for its three training seeds, except for one step on the uniform chain. The generalist is the only model that can be applied without knowing the family of the system. The six-family model and the single-family models also differ in their training recipe: they weight the correlator term four times ($w_E=4$ in Eq.~(\ref{eq:lpred})), which on the TFIM shortens the single-qubit valid prediction time (e.g.\ from 42 to 31 steps at $T=64$) without improving the correlators. Whether training on several families also helps on a family that is absent from training remains to be tested.

\subsection{Seen versus unseen Hamiltonians}
\label{sec:seen}

\begin{table}[t]
\caption{Valid prediction time $\kstar_1$ for a HaBICoP model trained on 64 fixed TFIM Hamiltonians (125 initial states each), tested on the same Hamiltonians with new initial states (512 trajectories) and on 20 new Hamiltonians (500 trajectories); quench protocol A. DLinear for each Hamiltonian: the protocol of Ref.~\cite{perciavalle2026}, one map per training Hamiltonian, fitted on its 125 trajectories and applied knowing which Hamiltonian is being predicted. Last row: the network of Table~\ref{tab:main}, trained on 8000 different Hamiltonians, on the same 20 new ones. The correlator time is $\kstar_2=2$, 2, 1, 1 for both networks on both test sets. Single training runs. Other linear forecasters that use the 64 training Hamiltonians are in Table~\ref{tab:linear_seen}.}
\label{tab:seen}
\begin{ruledtabular}
\begin{tabular}{lcccc}
 & $T=8$ & 16 & 32 & 64 \\
\hline
\multicolumn{5}{l}{64 Hamiltonians seen in training}\\
HaBICoP (trained on the 64)    & 13 & 28 & 60 & 53 \\
DLinear for each Hamiltonian   & 4 & 4 & 5 & 5 \\
In-context DMD                 & 4 & 4 & 4 & 6 \\
\multicolumn{5}{l}{20 new Hamiltonians}\\
HaBICoP (trained on the 64)    & 12 & 21 & 26 & 22 \\
In-context DMD                 & 4 & 4 & 4 & 5 \\
HaBICoP (trained on 8000)      & 12 & 23 & 38 & 25 \\
\end{tabular}
\end{ruledtabular}
\end{table}

How much does it cost not to know the Hamiltonian? We trained HaBICoP on 64 fixed Hamiltonians with 125 initial states each, the setting closest to Ref.~\cite{perciavalle2026}, and tested it on the same Hamiltonians with new initial states and on 20 new ones (Table~\ref{tab:seen}). On the Hamiltonians seen in training the model's valid prediction time reaches 60 steps; on new ones it drops to less than half for $T\ge32$. Here the Hamiltonian is fixed, and we can apply DLinear as in Ref.~\cite{perciavalle2026}: one linear map for each of the 64 Hamiltonians, fitted on its 125 training trajectories and applied knowing which Hamiltonian is being predicted. Each map takes the last $T+1$ values of an observable to its next 64 values, and is the same for all 435 observables; as in DLinear~\cite{zeng2023}, the input window is split into a trend (moving average over $\min(25,T+1)$ steps) and a remainder, each with its own map, and the two outputs are summed. The maps are fitted in closed form by ridge regression, with the regularization chosen on 20\% of the training trajectories of each Hamiltonian, and output the 64 predicted steps at once. Even so, DLinear reaches only 4--5 steps, and 6 steps with a 96-step context (9.6 time units, the length of the past window of that study); the network, which is not told the Hamiltonian, reaches 41 steps with the same context. In-context DMD, which ignores the training set, stays at 4--6 steps, and linear forecasters that use the training set in other ways, a library of the DMD operators of the 64 Hamiltonians and a single DLinear fitted on all of them, reach at most 9 steps (Appendix~\ref{app:linear}). 

We conclude that, with short contexts, linear maps on all 435 observables do not hold even on systems they have seen. With the same number of training trajectories spread over 8000 Hamiltonians, the network reaches 12--38 steps on the new Hamiltonians, at least as long as with 64 Hamiltonians at every context length (single training runs).

\subsection{Open quantum systems}
\label{sec:open}

\begin{table}[t]
\caption{Valid prediction times $\kstar_1/\kstar_2$ on open systems: the TFIM test Hamiltonians and initial states with amplitude damping and dephasing on every qubit, at rates unknown to the forecasters (quench protocol A). The networks with and without the contracting term were trained on open systems, the last one on closed systems only. Single training runs.}
\label{tab:open}
\begin{ruledtabular}
\begin{tabular}{lcccc}
 & $T=8$ & 16 & 32 & 64 \\
\hline
With contracting term       & 17/2 & 64/2 & 64/2 & 64/64 \\
Without contracting term    & 16/2 & 64/2 & 64/2 & 64/64 \\
Trained on closed systems   & 13/2 & 17/2 & 19/2 & 15/4 \\
In-context DMD              & 4/3 & 4/3 & 7/3 & 64/64 \\
Persistence                 & 2/1 & 2/1 & 3/1 & 56/4 \\
\end{tabular}
\end{ruledtabular}
\end{table}

The generator of Eq.~(\ref{eq:rollout}) has an optional contracting term, switched off in all the experiments above: $\mathcal G=\mathcal A-\mathcal A^{\top}-\mathbf 1_n\otimes SS^{\top}$, with $S=\sum_\mu\theta_\mu S_\mu$ built from learned matrices $S_\mu$ and the same coefficients $\theta_\mu$ as the diagonal blocks of $\mathcal A$, so that $e^{k\Delta t\,\mathcal G}$ can shrink the latent state but never amplify it. We tested HaBICoP on open systems: the TFIM Hamiltonians and initial states of the test set, with amplitude damping ($L=\sqrt{\gamma_1}\,\sigma^-$) and dephasing ($L=\sqrt{\gamma_\phi/2}\,Z$) on every qubit, evolved exactly with the Lindblad master equation. The rates $\gamma_1$ and $\gamma_\phi$ are drawn for each trajectory between 0.01 and 0.1 (in the units of the Hamiltonian, equal on all qubits) and, like the Hamiltonian, are unknown to the forecaster. Two networks were trained with the reference recipe on 8000 such trajectories, one with the contracting term and one without (Table~\ref{tab:open}).

Both predict single-qubit expectations for the whole 64-step window from contexts of 16 steps or more, whereas DMD crosses the threshold after 4--7 steps and persistence after 2--3 for $T\le32$. With $T=64$ the prediction starts when dissipation has slowed the dynamics so much that persistence holds for 56 steps, and both networks and DMD reach the full window; with the prediction starting at step 64, persistence holds for 56 steps for every context length, and $\kstar$ no longer discriminates. The error along the window still does: in the fixed-start protocol, 16 steps into the prediction, $\epsilon_1=0.09$--0.11 for the networks against 0.19--0.38 for DMD and 0.40 for persistence. 

Surprisingly, the contracting term appears to make little difference: the network without it is as accurate, with one-step errors within 0.004 of the other. The learned term is active, but it does not track the true rates (its norm is, if anything, anticorrelated with $\gamma_1$). At these rates a norm-preserving latent dynamics, read out by the anchored decoder of Eq.~(\ref{eq:anchor}), appears to describe the relaxation as well. On correlators the picture is that of closed systems, $\kstar_2=2$ for both networks for $T\le32$. The network trained on closed systems, applied without retraining, still predicts single-qubit expectations for 13--19 steps.

\subsection{The open problem: pointwise prediction of correlators}
\label{sec:correlators}

\begin{figure}[t]
\centering
\includegraphics[width=\columnwidth]{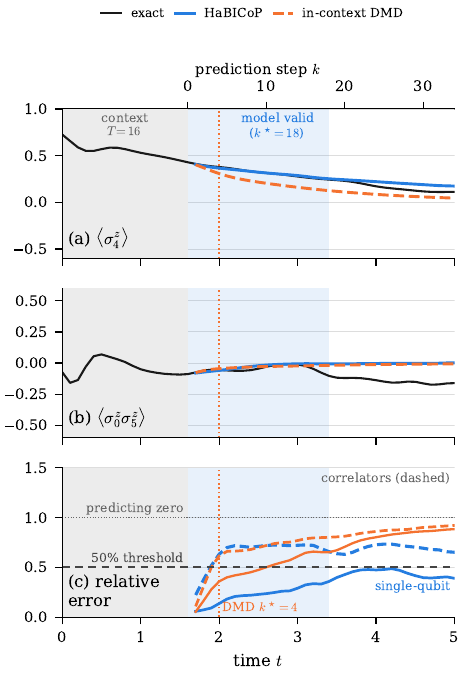}
\caption{One TFIM test trajectory (the first of the test set; quench protocol A, $\Delta t=0.1$, context $T=16$ steps, gray). (a) The single-qubit expectation and (b) the $zz$ correlator with the largest variation in the prediction window: exact (black), HaBICoP (blue), in-context DMD (orange, dashed). (c) Relative error of the model and of DMD on this trajectory, over all single-qubit expectations (solid) and over all $xx$, $yz$ and $zz$ correlators (dashed). The model follows the single-qubit expectation well beyond the point where DMD fails; neither forecaster follows the correlator for more than a few steps. Blue band: valid prediction time of the model on the test set at this $T$ ($\kstar_1=18$, Table~\ref{tab:main}); orange dotted line: that of DMD ($\kstar_1=4$). Top axis: prediction step. Shown up to $t=5$ (34 steps); the statistics over 64 steps are in Fig.~\ref{fig:rel}.}
\label{fig:example}
\end{figure}

The advantage of HaBICoP is confined to single-qubit expectations. For two-qubit correlators the valid prediction time is 1--2 steps (Table~\ref{tab:main}), slightly shorter than that of DMD (2--3) and, for $T\ge32$, no longer than that of persistence; already at $k=1$ the relative correlator error is 23--33\%, against 7--13\% for DMD and 35--37\% for persistence. Beyond a few steps the correlator error of both the model and DMD is close to $\epsilon_2=1$, the error of predicting zero (at $T=32$, $\epsilon_2(16)=1.03$ for the model and 0.92 for DMD; Fig.~\ref{fig:rel}b). Figure~\ref{fig:example} shows the typical behavior: the model follows the relaxation of single-qubit expectations well beyond the point where DMD has failed, but predicts smooth correlators that miss their fluctuations.

\emph{Comparison with linear forecasters.} No linear forecaster does better. In-context DMD holds for 2--3 steps, and the other linear forecasters of Appendix~\ref{app:linear} for at most 3 (Table~\ref{tab:linear}). In the fixed-Hamiltonian setting of Ref.~\cite{perciavalle2026}, a linear forecaster predicts connected $ZZ$ correlators, $\ev{Z_iZ_j}-\ev{Z_i}\ev{Z_j}$, with a small absolute error. On our data, the same forecaster, fitted and applied as in that study, with one map per Hamiltonian and a past window of the same duration (Sec.~\ref{sec:seen}), also has a small one-step error on the connected correlators, 5--6\%, but it holds for at most three steps, like every other forecaster, and our model does not predict correlators even on the 64 Hamiltonians seen in training. Fixing the Hamiltonian is therefore not what makes correlators predictable there. The difference must lie in the other differences between the two studies: the system (a chaotic PXP chain), the time step, the observables and, above all, the error metric. With an absolute threshold (root-mean-square error $\le0.05$) instead of a relative one, the same per-Hamiltonian map with a 96-step context holds for the whole 64-step window on single-qubit expectations, because at late times the observables are small and so is any forecast of them. Pointwise prediction is also what fails in transformer forecasts of chaotic semiclassical many-body dynamics, which reproduce statistical properties but not individual trajectories~\cite{jang2026}.

\emph{Why correlators are harder.} We attribute this failure to the hidden quantum state, which no forecaster here reconstructs, and offer three arguments; they are hypotheses, supported but not proven by the diagnostic tests summarized in Sec.~\ref{sec:discussion}. First, the two kinds of observables ask different things of the forecaster. All our Hamiltonians are two-local, so the Heisenberg equation $d\ev{P}/dt=\ev{i[H,P]}$ of a single-qubit operator involves only one- and two-qubit operators: given the Hamiltonian, the rate of change of every single-qubit expectation is fixed by the last observed frame. The equation of a two-qubit correlator involves three-qubit operators, which are never observed (Sec.~\ref{sec:related}): already its first derivative depends on a part of the state that the forecaster must infer from the history of the context. Identifying the dynamics is thus enough to start predicting single-qubit expectations, but not correlators, and this would explain why knowing the Hamiltonian, by training on it, extends the former and not the latter (Sec.~\ref{sec:seen}). Second, the state is large compared with what a short context shows. A pure state of ten qubits has about $2\times10^3$ real parameters, against 435 numbers per frame, and consecutive frames are strongly correlated and can be combined only through a Hamiltonian that is itself unknown. If the context leaves the state undetermined, the forecast that minimizes the mean squared error of Eq.~(\ref{eq:lpred}) is the average over all states compatible with it: an average over fluctuations of unknown phase is smooth and decays toward zero, which is what the model predicts (Fig.~\ref{fig:example}b) and why its error approaches that of predicting zero. Third, the latent state of HaBICoP is not designed to hold such a state. It consists of one vector per qubit, and the correlators are decoded as bilinear functions of the vectors of the two qubits, Eq.~(\ref{eq:dec_e}); this form is natural for product states, whose correlators are products of single-qubit quantities, but it has no variable attached to a pair or to a larger group of qubits in which the entanglement built by the dynamics could be stored and propagated. The first two arguments concern any forecaster that sees only low-weight observables, the third only ours; we do not know their relative weight, nor whether a short context contains enough information to determine the state at all.

\section{Discussion and outlook}
\label{sec:discussion}

When the Hamiltonian is fixed and a long record of one trajectory~\cite{kaneko2025} or many trajectories of the same system~\cite{perciavalle2026} are available, linear forecasting of quantum many-body observables is surprisingly effective. We have shown that in the Hamiltonian-blind setting, in which the Hamiltonian, its couplings and its graph change from one input to the next and the forecaster sees only a short context of one- and two-qubit observables, linear prediction identified from the context loses accuracy after 4--5 steps, while HaBICoP, a transformer with a structured, norm-preserving latent generator, keeps single-qubit predictions within $50\%$ relative error for 12--42 steps; a single model trained on six Hamiltonian families keeps its advantage on all of them without being told the family. This is a first step toward forecasters that can be applied, without retraining, to quantum devices they have never seen.

The limit of our results is the pointwise prediction of two-qubit correlators, which in closed systems no forecaster we tested, linear or learned, follows for more than a few steps. Our diagnostics point to the hidden quantum state rather than to the Hamiltonian: training on the very Hamiltonians of the test set more than doubles the single-qubit valid prediction time for $T\ge32$ but leaves that of the correlators unchanged (Sec.~\ref{sec:seen}), as does weighting the correlators more in the loss; and an exact simulation in which the Hamiltonian and the full ten-qubit state are fitted to the context, which we ran on 12 test trajectories, reproduces the correlators when the context starts from the product initial state, which can be read off the first frame, but fails within a few steps when it starts from an entangled one. 

Future work should therefore aim at forecasters that learn, from the context, a representation of the quantum state itself, either explicitly, as a tensor network~\cite{schollwock2011} or a neural-network quantum state~\cite{torlai2018}, or implicitly, by predicting in a learned latent space in the spirit of joint-embedding predictive architectures~\cite{lecun2022,assran2023}, which have recently been used to infer Hamiltonians from measured quantum dynamics~\cite{wang2026}; networks trained on observables have already been shown to acquire a partial implicit representation of the state~\cite{schmidt2025}. It should also test the model in the conditions of an experiment: expectation values affected by shot noise~\cite{huang2020}, more qubits, to which the architecture applies without changes, and Hamiltonian families absent from training; and compare it with stronger linear baselines and other learned forecasters. A natural extension is to continuous-variable systems such as photonic processors, where the observables are the moments of the field quadratures. There the picture changes in an instructive way: under quadratic Hamiltonians the first and second moments obey a closed linear system, so the hierarchy that limits our correlators appears only with non-Gaussian elements. An in-context forecaster would then target circuits and channels whose parameters are unknown and vary, a setting where learning methods are already used to characterize photonic devices~\cite{Rosati2022}, to design~\cite{Rosati2023} and calibrate~\cite{Bilkis2021a} optical receivers, and where codes must work for a whole family of channels~\cite{Cacioppo2021,Rosati2021}. 

Already in its present form, however, a single trained HaBICoP model forecasts the local observables of Hamiltonians, interaction graphs and dissipation rates it has never seen, from a few measured frames and without retraining. This makes in-context forecasting a concrete tool for quantum simulators and processors, where local expectation values are what the experiment returns: the same model could follow different devices and disorder realizations, anticipate the outcome of measurements not yet taken, and flag a drift of the calibration when its forecasts depart from the data. We expect that, combined with a learned representation of the state, this approach will extend from local observables to the correlations that make quantum many-body dynamics hard.

\section*{Data availability}
{\raggedright The data sets are generated from fixed random seeds by the script \texttt{scripts/make\_datasets.sh} of the repository below. The results of the runs reported in this paper, namely the relative-error curves of the model and of the baselines for every context length, together with the full configuration of each run, its training curves and the commit of the code that produced it, are in the same repository, at \url{https://github.com/alessio-pecilli/Hamiltonian-Blind-In-Context-Propagator/tree/main/docs/data/runs}, and can be browsed in the dashboard below. Trained models are available from the authors upon reasonable request.\par}

\section*{Code availability}
{\raggedright The code, configuration files and scripts used for training and evaluation are available at \url{https://github.com/alessio-pecilli/Hamiltonian-Blind-In-Context-Propagator}. The configuration of each run is stored with its results (see Data availability); the default configuration file in the repository is not that of every run. An interactive dashboard with all runs is at \url{https://alessio-pecilli.github.io/Hamiltonian-Blind-In-Context-Propagator/}.\par}

\begin{acknowledgments}
M.R. acknowledges support by MUR (project FIS-2023-03472, ``SuNRISE'' CUP F53C24001760001). We acknowledge the CINECA award under the ISCRA initiative, projects ``QuSALa'' and ``ManQO-GPT'', for the availability of high-performance computing resources and support on Leonardo.
\end{acknowledgments}

\section*{Author contributions}
A.P.: methodology, software, investigation, formal analysis, visualization, writing (original draft). M.R.: conceptualization, supervision, writing (review and editing).

\section*{Conflict of interest}
The authors declare no conflict of interest.

\section*{AI use disclosure}
Claude (Anthropic), used through Claude Code with Claude Opus models, assisted with code generation and debugging, data analysis, figure generation, and drafting and revision of this manuscript. The authors directed this use, checked the code with unit tests and the results against independent evaluations, revised the text, and take full responsibility for the content.

\appendix

\section{Other linear forecasters}
\label{app:linear}

Besides in-context DMD, we tested three linear forecasters suggested by the recurrence argument of Sec.~\ref{sec:intro} and by DLinear~\cite{zeng2023,perciavalle2026}. When the Hamiltonian varies, the analogue of DLinear is a single map trained across all training Hamiltonians, which can only capture what their dynamics have in common; the in-context analogue is a recurrence with coefficients shared by all observables, fitted on the context. When a fixed set of training Hamiltonians is available, a library of their DMD operators gives the linear approach a learned prior.

\emph{Shared in-context recurrence.} The recurrence of Sec.~\ref{sec:intro}, $\hat o_{t+1}[c]=\sum_{l=0}^{p-1}a_l\,o_{t-l}[c]$, with the same $p$ coefficients for all observables $c$, fitted on the context by ridge regression on all its $M(T-p+1)$ equations (regularization $10^{-6}$ relative to the trace of the Gram matrix) and then iterated. We tried $p=T/4$, $T/2$ and $T$, with and without subtracting the context mean of each observable, and report $p=T$, the best.

\emph{Global DLinear.} The DLinear map of Sec.~\ref{sec:seen}, from the last $T+1$ values of an observable to its next 64 values and the same for all 435 observables, fitted once on all windows of all training trajectories, i.e.\ on all training Hamiltonians together, separately for each context length. The regularization chosen on the validation set is so small that the fit is in practice unregularized least squares. At test time the maps are not refitted, and the 64 predicted steps are output at once.

\emph{Library of linear operators.} For the experiment with 64 fixed training Hamiltonians (Sec.~\ref{sec:seen}) we fit one single-frame DMD operator per training Hamiltonian on all its training trajectories, and predict with a linear combination of the library whose weights are fitted on the context (ridge regularization $10^{-6}$ relative to the trace of the Gram matrix, in both fits).

\begin{table}[t]
\caption{Valid prediction times of the linear forecasters on the TFIM test set (500 unseen Hamiltonians, quench protocol A), as in Table~\ref{tab:main}. All three forecasters are deterministic.}
\label{tab:linear}
\begin{ruledtabular}
\begin{tabular}{lcccc}
 & $T=8$ & 16 & 32 & 64 \\
\hline
\multicolumn{5}{l}{$\kstar_1$ (single-qubit)}\\
In-context DMD & 4 & 4 & 4 & 5 \\
Shared in-context recurrence & 4 & 4 & 5 & 6 \\
Global DLinear & 4 & 4 & 4 & 4 \\
\multicolumn{5}{l}{$\kstar_2$ (correlators)}\\
In-context DMD & 3 & 3 & 2 & 2 \\
Shared in-context recurrence & 3 & 3 & 3 & 3 \\
Global DLinear & 3 & 2 & 2 & 2 \\
\end{tabular}
\end{ruledtabular}
\end{table}

\begin{table}[t]
\caption{Valid prediction time $\kstar_1$ of the linear forecasters that use the 64 fixed training Hamiltonians of Table~\ref{tab:seen}, on the same Hamiltonians with new initial states and on 20 new Hamiltonians (quench protocol A). In-context DMD is repeated for reference.}
\label{tab:linear_seen}
\begin{ruledtabular}
\begin{tabular}{lcccc}
 & $T=8$ & 16 & 32 & 64 \\
\hline
\multicolumn{5}{l}{64 Hamiltonians seen in training}\\
Library of 64 DMD operators    & 6 & 7 & 9 & 9 \\
Global DLinear (fitted on the 64) & 4 & 4 & 4 & 4 \\
In-context DMD                 & 4 & 4 & 4 & 6 \\
\multicolumn{5}{l}{20 new Hamiltonians}\\
Library of 64 DMD operators    & 4 & 5 & 5 & 5 \\
Global DLinear (fitted on the 64) & 4 & 4 & 4 & 4 \\
In-context DMD                 & 4 & 4 & 4 & 5 \\
\end{tabular}
\end{ruledtabular}
\end{table}

Table~\ref{tab:linear} compares the first two with in-context DMD on the TFIM test set. The shared recurrence has the smallest one-step error of all forecasters, $\epsilon_1(1)=0.019$--0.020 (in-context DMD: 0.034--0.046; the model: 0.060--0.066), and holds one step longer than DMD at $T=32$ and 64, but it crosses the threshold after 4--6 steps. The global DLinear, fitted on the trajectories of all 8000 training Hamiltonians, starts at $\epsilon_1(1)=0.027$--0.033 and stops at 4 steps for every context length. The same holds in the fixed-start protocol of Sec.~\ref{sec:context}: 4--6 steps for the recurrence, 3--4 for the global DLinear and 3--5 for DMD. On the six-family test set (quench protocol A), the recurrence holds for 4--5 steps, like DMD, and a global DLinear fitted on the six-family training set for 3 steps at every context length; with the prediction starting at step 64 it holds for 2--3 steps on every family, also on the XXZ and Heisenberg families, where DMD reaches 16--18 steps at $T=64$ (Fig.~\ref{fig:fam}).

With the 64 fixed training Hamiltonians (Table~\ref{tab:linear_seen}), the library of their DMD operators gains a few steps over in-context DMD on the seen Hamiltonians (6--9 against 4--6) and at most one on new ones. The global DLinear fitted on the 64 reaches 4 steps on seen and new Hamiltonians alike, and gains only on the one-step correlator error ($\epsilon_2(1)=0.05$--0.07 on the seen Hamiltonians, against 0.06--0.10 on new ones). None of these forecasters holds for more than 9 steps in any of our tests, and none approaches HaBICoP.

\bibliography{refs}

\end{document}